\documentclass[reprint,amsmath,amssymb,aps]{revtex4-2}
\usepackage{float}
\usepackage{appendix}
\usepackage{lipsum}
\usepackage[colorlinks, citecolor=blue,urlcolor=blue,linkcolor=blue,runcolor=filecolor]{hyperref}
\usepackage{url}
\usepackage{amsmath}
\usepackage{subfigure}
\allowdisplaybreaks[4]
\usepackage{graphicx}
\usepackage{dcolumn}
\usepackage{bm}
\usepackage{amsfonts}
\usepackage{amssymb}
\usepackage{array}
\usepackage{graphics}
\usepackage{hyperref}
\usepackage{upgreek}
\begin{document}

\title{Constraints on sub-GeV scalars from the lepton anomalous magnetic moment and the weak equivalence principle test}

\author{Xitong Mei\textsuperscript{1,2}}
\author{Dongfeng Gao\textsuperscript{1,3,}}
\altaffiliation{Email: dfgao@wipm.ac.cn}
\author{Wei Zhao\textsuperscript{4}}
\author{Jin Wang\textsuperscript{1,3,5,}}
\altaffiliation{Email: wangjin@wipm.ac.cn}
\author{Mingsheng Zhan\textsuperscript{1,3,5,}}
\altaffiliation{Email: mszhan@wipm.ac.cn}

\vskip 0.5cm
\affiliation{1 State Key Laboratory of Magnetic Resonance and Atomic and Molecular Physics, Wuhan Institute of Physics and Mathematics, Innovation Academy for Precision Measurement Science and Technology, Chinese Academy of Sciences, Wuhan 430071, China\\
2 School of Physical Sciences, University of Chinese Academy of Sciences, Beijing 100049, China\\
3 Hefei National Laboratory, Hefei 230088, China\\
4 Shandong University of Aeronautics, Binzhou 256600, China\\
5 Wuhan Institute of Quantum Technology, Wuhan 430206, China}

\date{\today}

\begin{abstract}
New scalars coupled to standard-model particles can contribute to the discrepancy of the lepton anomalous magnetic moment and the violation of the weak equivalence principle. Utilizing three high precision experimental results (the electron anomalous magnetic moment obtained with the Cesium recoil experiment, the muon anomalous magnetic moment from the Fermilab muon $g-2$ collaboration, and the weak equivalence principle test by the MICROSCOPE mission) jointly, we can get full constraints on three coupling parameters in the reduced linear scalar model in the sub-MeV to sub-GeV mass range. For a typical scalar mass $m_\phi= 50 \,\rm{MeV}$, the improved bounds on scalar-lepton and scalar-photon couplings are: $|\lambda_e| \lesssim 2.3\times 10^{-5}$, $|\lambda_\mu| \lesssim 5.0\times 10^{-4}$, and $|\lambda_\gamma| \lesssim 1.8\times 10^{-12}$ ${\rm eV^{-1}}$. We find that the naive scaling relationship between $\lambda_e$ and $\lambda_\mu$ is obeyed. However, the minimal SM extension by one scalar is not favored by three experiments in the mass range $1.0\,{\rm MeV}\lesssim m_{\phi}\lesssim30.7\,{\rm MeV}$.
\end{abstract}


\maketitle

\section{Introduction}\label{sec:1}
Hypothetical spin-0 bosons have attracted wide attention in searching for new physics beyond the standard model (SM) of particle physics. Such particles are proposed as remedies for a board kind of issues, for example, axions introduced to solve the strong CP problem \cite{PhysRevLett.38.1440,PhysRevLett.40.223,PhysRevLett.40.279,DINE1981199,Zhitnitsky:1980tq,PhysRevLett.43.103,SHIFMAN1980493,Peccei2008}, axion-like-particle (ALP) as candidates for dark matter (DM) \cite{essig2013,Jaeckel2010,Choi2021,Calibbi2021,Ema2017,PhysRevD.95.095009,PhysRevD.95.043541,PhysRevLett.115.221801,Gupta2016,PhysRevD.100.055010}, extensions of the scalar sector of the  SM \cite{Patt2006fw,PhysRevD.75.037701,PhysRevD.77.035005,PhysRevD.82.043533,BRANCO20121,GROSSMAN1994355,KONETSCHNY1977433,PhysRevD.22.2227,DORSNER20161,PhysRevD.104.015035}, moduli \cite{PhysRevD.99.095028,Allahverdi2021,PhysRevD.104.123528,Conlon_2006,Svrcek_2006,PhysRevD.81.123530} from string theory, inflaton in cosmology \cite{LINDE1983177,RevModPhys.69.373,PhysRevD.39.399,MAZUMDAR201185,PhysRevLett.118.071802,fspas.2019.00055,DAVOUDIASL2005117,Daido2017}, and dilaton in gravitational physics  \cite{PhysRev.124.925,PhysRevD.82.084033}. The couplings of such hypothetical spin-0 bosons to the SM particles can be either fundamental or effective. Depending on the  mechanism associated with the sign of new physics, the search of such particles can be carried out by various experimental methods \cite{battaglieri2017,Snowmass2021,PhysRevD.110.030001,PR2025448}.

Due to the significant improvement in experimental measurements, the lepton anomalous magnetic moment $a_l$ has been employed as a pivotal probe for hypothetical spin-0 bosons. The SM prediction of $a_l$ has been calculated in many studies, for example, Refs. \cite{PhysRevLett.109.111807,atoms7010028,volkov2024} for the electron, and Refs. \cite{PhysRevLett.109.111808,AOYAMA20201,colangelo2022prospects} for the muon. Usually, the SM calculation of $a_l$ can be written as a function of the fine structure constant $\alpha$. Combined with measurements of the Rydberg constant and the corresponding atomic masses, the state-of-art value of $\alpha$ can be obtained by atomic recoil experiments \cite{Parker2018, Morel2020}. If one assumes that the discrepancy $\delta a_l$ between the SM prediction and the measurement of $a_l$ is caused by hypothetical spin-0 bosons, then $\delta a_l$ could be used to constrain their masses and coupling parameters (for example, see Refs. \cite{PhysRevD.63.091301,PhysRevD.93.035006}).

For the muon, the determination of the discrepancy $\delta a_\mu^{\mathrm{EXP}}$ underwent dramatic changes. The main difficulty comes from the calculation of the SM prediction $a_{\mu}^{\mathrm{SM}}$. In the first White Paper (WP2020), the Muon $g-2$ Theory Initiative gave the best SM prediction at the time, $a_{\mu}^{\mathrm{SM}}(2020)=116591810(43)\times 10^{-11}$ \cite{AOYAMA20201}. In 2023, after analyzing the data collected in 2019 and 2020, the Fermilab Muon $g-2$ collaboration announced the best experimental world average value at the time, $a_{\mu}^{\mathrm{Meas}}(2023)=116592059(22)\times 10^{-11}$ \cite{PhysRevLett.131.161802}. These two values produced an experimental result, $\delta a_{\mu}^{\rm EXP}(2023)=a_{\mu}^{\mathrm{Meas}}(2023)-a_{\mu}^{\mathrm{SM}}(2020)=2.49(48)\times 10^{-9}$. The confidence level was about 5.2$\sigma$, which was a quite strong sign of new physics. However, things changed dramatically in 2025. With the improvement in calculating the leading-order hadronic-vacuum-polarization contribution, the Muon $g-2$ Theory Initiative published an updated SM prediction, $a_{\mu}^{\mathrm{SM}}(2025)=116592033(62)\times 10^{-11}$ in the updated White Paper (WP2025) \cite{wp25}. In June 2025, the Fermilab Muon $g-2$ collaboration announced the updated experimental world average, $a_{\mu}^{\mathrm{Meas}}(2025)=1165920715(145)\times 10^{-12} $ \cite{7clf-sm2v}.  These two updated values would yield an updated experimental determination of the discrepancy,
\begin{equation}
	\label{damuon} \delta a_{\mu}^{\rm EXP}(2025)=3.9(6.4)\times 10^{-10} ,
\end{equation}
which will be used in this work. Obviously, at the 0.6$\sigma$ precision level, there is no tension between the SM prediction and the experimental one. Thus, there is no sign of new physics so far.

For the electron, the anomalous magnetic moment has been measured directly with one-electron quantum cyclotrons, where the updated result is $a_e^{\mathrm{Meas}}=1159652180.59(13)\times{10}^{-12}$ \cite{Fan2023}. The SM calculation $a_e^{\mathrm{SM}}$ has been worked out in many papers, whose value is determined by the value of $\alpha$ in the end \cite{PhysRevLett.109.111807,atoms7010028,volkov2024}. The subtlety is that there are two state-of-art results from two atomic recoil experiments, which are in tension with each other. For the $^{133}$Cs atom, the experiment gave the result, $\alpha_{{\rm Cs}}^{\,-1}=137.035999046(27)$ \cite{Parker2018}. For the $^{87}$Rb atom, the experiment gave the result, $\alpha_{{\rm Rb}}^{\,-1}=137.035999206(11)$ \cite{Morel2020}. These two results differ by 5.5$\sigma$ from each other. Accordingly, one would have two different SM predictions: $a_e^{\mathrm{SM}}(\alpha_{\mathrm{Cs}})=1159652181.61(23)\times{10}^{-12}$ \cite{Parker2018} and $a_e^{\mathrm{SM}}(\alpha_{\mathrm{Rb}})=1159652180.252(95)\times{10}^{-12}$ \cite{Morel2020}.
Thus, for the electron, the discrepancy between the SM prediction and the measurement is: 	
\begin{equation}
	\delta a_e^{\rm EXP}(\mathrm{Cs})= a_e^{\mathrm{Meas}}-a_e^{\mathrm{SM}}(\alpha_{\mathrm{Cs}})=-1.02(26)\times{10}^{-12}.
\label{daelectron}
\end{equation}
The discrepancy is about -3.9$\sigma$ for $^{133}$Cs. In other words, there is a sign of new physics at the 3.9$\sigma$ level, although the signs are not so convincing. The case of $^{87}$Rb was discussed in our previous work \cite{Mei2025}, and we will focus on the result $\delta a_e^{\rm EXP}(\mathrm{Cs})$ in this work. 

The weak equivalence principle (WEP) states that the trajectory of a freely falling test body does not depend on its internal structure and composition \cite{Will2014}. If hypothetical spin-0 particles couple to SM particles, they will lead to variations in atomic masses and atomic internal energy levels and finally end up with a change in the mass of the Earth. Therefore, the WEP is violated  \cite{PhysRev.124.925, PhysRevD.82.084033, PhysRevLett.120.141101, Zhao2022}. The MICROSCOPE mission \cite{PhysRevLett.129.121102,Touboul2022} has achieved the state-of-art bound on the WEP violation, where the Eötvös parameter $\eta(\mathrm{Pt, Ti})$ is found to be
\begin{equation} \label{etaresult} 
 \eta(\mathrm{Pt, Ti})^{\rm EXP}=-1.5(2.7)\times{10}^{-15}.
\end{equation} 
Although there is no indication of new physics even at the -0.6$\sigma$ level, the MICROSCOPE result (\ref{etaresult}) can still be useful in constraining the hypothetical spin-0 particle's mass and coupling parameters.

In this work, we study the possibility of utilizing a new scalar field to provide an explanation for the discrepancy of the electron anomalous magnetic moment (\ref{daelectron}), the discrepancy of the muon anomalous magnetic moment (\ref{damuon}), and the WEP violation (\ref{etaresult}). We restrict our attention on the scalar coupling to the photon and its Yukawa couplings to leptons. In the mass range around sub-MeV to sub-GeV, new constraints on the scalar particle are obtained, which cannot be derived by using the three experiments individually. As pointed out in our former work \cite{Mei2025}, the advantage of combining three experiments together stems from the fact that they encompass all four fundamental interactions.

This paper is organized as follows. In Sect.~\ref{sec:2}, we introduce the Lagrangian of the reduced linear scalar coupling model. The results of the scalar contribution to the lepton anomalous magnetic moment and to the Eötvös parameter are summarized. In Sect.~\ref{sec:3}, we give full constraints of all three scalar-photon and scalar-lepton couplings with the three independent experimental results simultaneously. We show that the naive scaling between the scalar-muon coupling and scalar-electron coupling is favored by three experiments. In Sect.~\ref{sec:4}, Constraints on the minimal SM extension model in the scalar sector are discussed. Finally, conclusion and discussion are given in Sect. \ref{sec:5}.

\section{The scalar model and its contributions to $\delta a_l$ and $\eta$}\label{sec:2}

Let us first write down the reduced linear coupling model of the scalar $\phi$, in which linear couplings to the photon and the SM leptons are assumed. Following Ref. \cite{PhysRevD.82.084033}, the interaction terms can be formally written as 

\begin{eqnarray}\label{scalarmodel}
	\mathcal{L}'_{int}=&&\phi\left[\lambda_{\gamma} F_{\mu\nu}F^{\mu\nu}+\sum_{l=e,\mu}\lambda_l\bar{\psi}_l\psi_l\right],
\end{eqnarray}
where $\psi_l$ stands for the lepton fields for $l=e, \mu$. $\lambda_{\gamma}$ and $\lambda_l$ denote the coupling to the photon, and the dimensionless Yukawa coupling to leptons, respectively.


\begin{figure}[h]
	\centering	
	\includegraphics[width=0.2\textwidth]{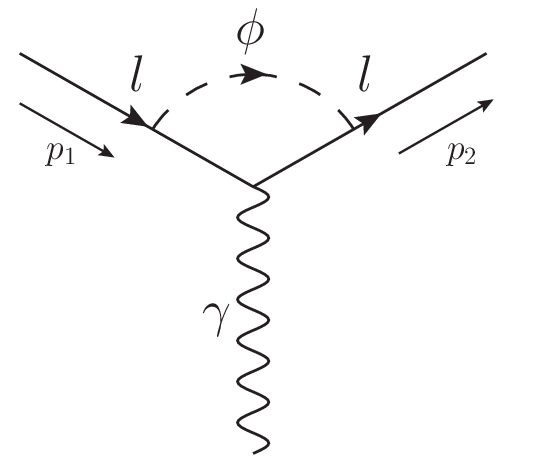}
	\caption{\label{fig3a} The Scalar-Lepton-Lepton loop diagram}
\end{figure}
\begin{figure}[h]
	\centering
	\includegraphics[width=0.4\textwidth]{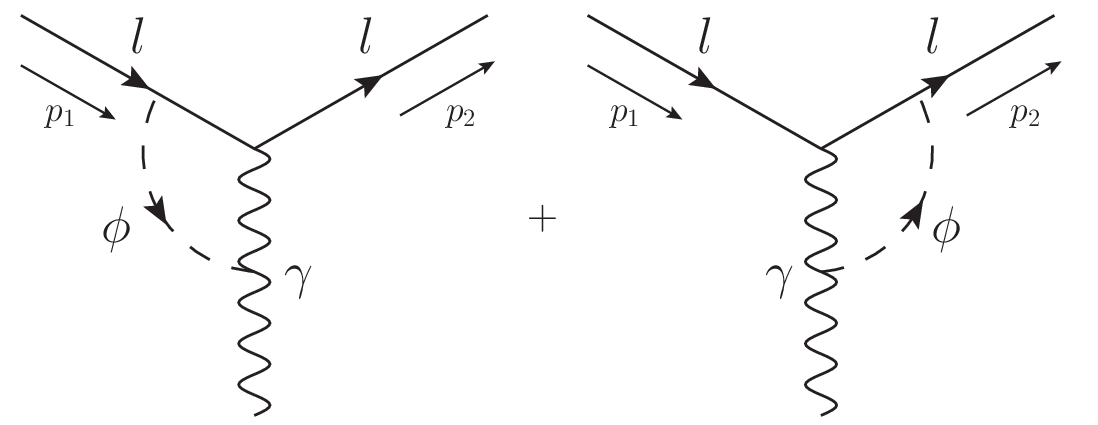}
	\caption{\label{fig5a} The Scalar-Lepton-Photon loop diagrams}
\end{figure}

As we calculated in our previous work \cite{Mei2025}, at one-loop level, two types of Feynman diagrams would contribute to the lepton anomalous magnetic moment. One is called the Scalar-Lepton-Lepton loop diagram (Fig. \ref{fig3a}) and the other is called the Scalar-Lepton-Photon loop diagram (Fig. \ref{fig5a}). The details of the calculation are given in Ref. \cite{Mei2025}, and the total one-loop contribution of the scalar field to $\delta a_{l}$ are found to be
\begin{equation}\label{deltaa}
	\delta a_{l}=\delta a_{l1}+\delta a_{l2}={\lambda_l}^2 a_{sll}(r_l)+\lambda_l \lambda_{\gamma} m_{l} b_{sl\gamma}(r_l)\, ,
\end{equation}
where
\begin{widetext}
	\begin{eqnarray}
	a_{sll}(r_l)=
	\begin{cases}
		\frac{-2{r_l}^2-{r_l}^2\ln{r_l}^2 (3-{r_l}^2)-2\sqrt{4{r_l}^2-{r_l}^4}({r_l}^2-1)\cos^{-1}(\frac{r_l}{2})+3}{16\pi^2}, &  r_l \leqslant 2,\\ 
		
		\frac{-2{r_l}^2-{r_l}^2\ln{r_l}^2 (3-{r_l}^2)-2\sqrt{{r_l}^4-4{r_l}^2}({r_l}^2-1)\cosh^{-1}(\frac{r_l}{2})+3}{16\pi^2}, & r_l \geqslant 2.
	\end{cases}
\end{eqnarray}
\end{widetext}
and
\begin{widetext}
	\begin{eqnarray}
	b_{sl\gamma}(r_l)=
	\begin{cases}
		\frac{-2{r_l}^2-{r_l}^2\ln{r_l}^2 (6-{r_l}^2)-2\sqrt{4{r_l}^2-{r_l}^4}({r_l}^2-4)\cos^{-1}(\frac{r_l}{2})+18}{48\pi^2}, &  r_l \leqslant 2,\\ 
		
		\frac{-2{r_l}^2-{r_l}^2\ln{r_l}^2 (6-{r_l}^2)-2\sqrt{{r_l}^4-4{r_l}^2}({r_l}^2-4)\cosh^{-1}(\frac{r_l}{2})+18}{48\pi^2}, &  r_l \geqslant 2.
	\end{cases}
\end{eqnarray}
\end{widetext}
Here $r_l\equiv m_{\phi}/m_l$, where $m_{\phi}$ is the mass for $\phi$. $\delta a_{l1}$ and $\delta a_{l2}$ stand for contributions from Fig. \ref{fig3a} and Fig. \ref{fig5a}, respectively. 

As noted in Ref. \cite{Mei2025}, signs of $a_{sll}(r_l)$ and $b_{sl\gamma}(r_l)$ depend on $m_{\phi}$. For the case of positive $\delta a_e^{\rm EXP}(\mathrm{Rb})$, the favorite mass range is $m_{\phi}< m_e$. While, for the case of negative $\delta a_e^{\rm EXP}(\mathrm{Cs})$, the favorite mass range is from sub-MeV to sub-GeV, which will be the focus in this work.


In Refs. \cite{PhysRevD.82.084033,Zhao2022}, The $\phi$ contribution to the Eötvös parameter has been calculated in detail. Here, we quote the results as follows. For two test bodies freely falling towards the Earth, the Eötvös parameter $\eta$ is deduced to be
\begin{eqnarray}\label{etaequation}
	\eta=&&\left(1+\frac{R_E}{\Lambda_{\phi}}\right)I\left(\frac{R_E}{\Lambda_{\phi}}\right)(\zeta_{A}-\zeta_{B})\zeta_E e^{-R_E/\Lambda_{\phi}}\, , \nonumber\\
	&&	I(x)\equiv\frac{3(x\cosh{(x)}-\sinh{(x)})}{x^3}\, ,
\end{eqnarray}
where $R_E$ is the radius of the Earth, $\Lambda_{\phi}\equiv\hbar/m_{\phi}$ is the Compton wavelength of the scalar $\phi$. $\zeta_{A, B}$ is the scalar-charge for a mass, and $\zeta_{\rm E}$ is the scalar-charge for the Earth.

According to Refs. \cite{PhysRevLett.120.141101,PhysRevLett.129.121102,Touboul2022}, the MICROSCOPE mission result (\ref{etaresult}) was obtained for a pair of test masses with different
compositions [PtRh(90/10) and TiAlV(90/6/4) alloys]. Then, the Eötvös parameter $\eta(\mathrm{Pt, Ti})$ for the MICROSCOPE mission is calculated to be 
\begin{eqnarray}\label{etaMICROSCOPE1}
&&\eta'(\mathrm{Pt,Ti})=\left(1+\frac{R_E}{\Lambda_{\phi}}\right)I\left(\frac{R_E}{\Lambda_{\phi}}\right)e^{-\frac{R_E}{\Lambda_{\phi}}}\left(-3.824\times10^{35}\lambda_e^2\right.\nonumber\\
&&\left. +6.179\times10^{50}\lambda_{\gamma}^2\cdot{\rm eV}^2
-4.328\times10^{43}\lambda_e\lambda_{\gamma}\cdot{\rm eV}\right).
\end{eqnarray}

Note that, in the following discussion, constraints on coupling parameters in the linear model are set at the 3.9$\sigma$ level, which is the maximal confidential level of new physics from all three experimental results: (\ref{damuon}), (\ref{daelectron}), and (\ref{etaresult}).

\section{Full constraints on $\lambda_e$, $\lambda_{\mu}$ and $\lambda_{\gamma}$}\label{sec:3}

\begin{figure}[htbp]
	\subfigure[]{
		\includegraphics[width=0.5\textwidth]{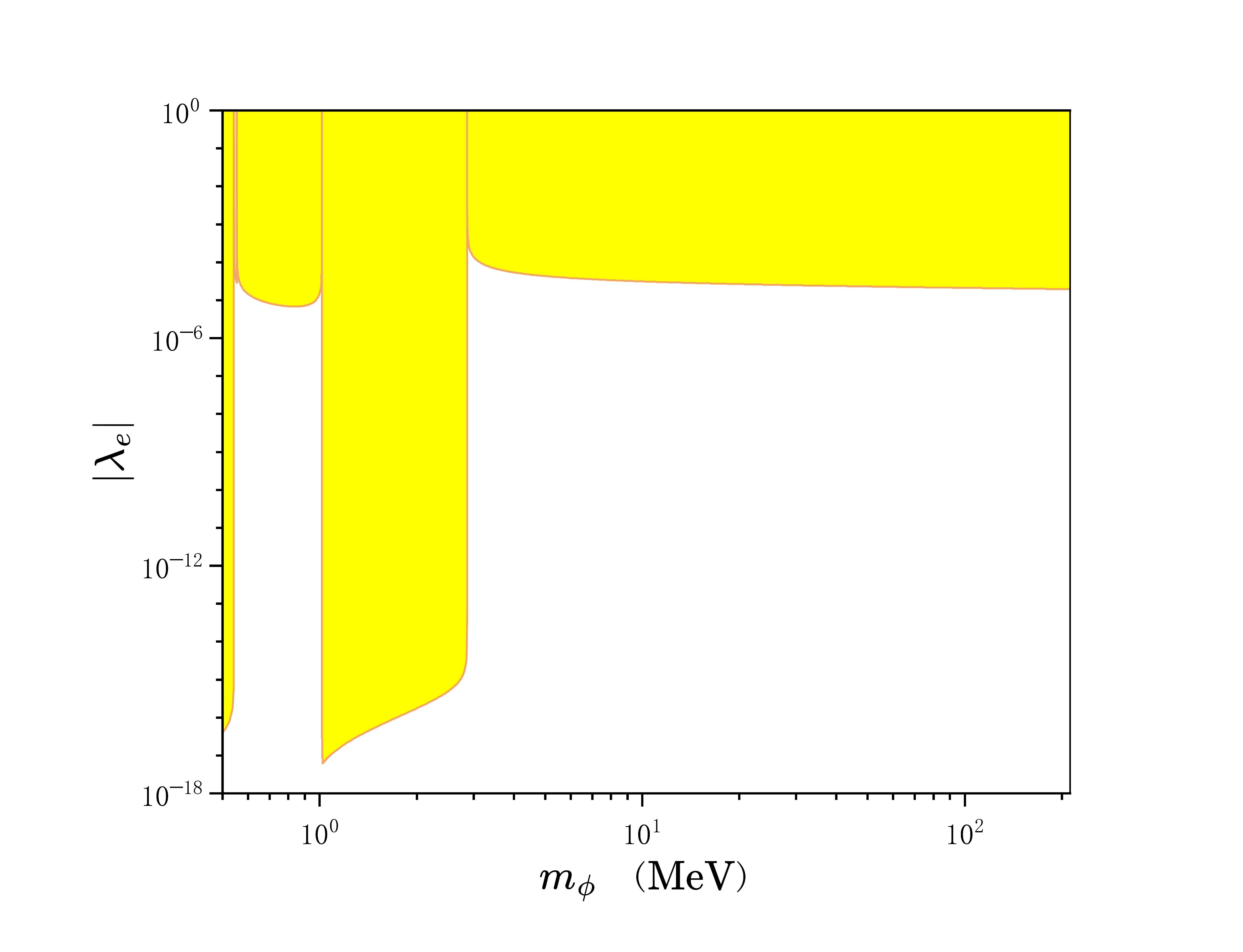}
		\label{fig10}}
		\subfigure[]{
		\includegraphics[width=0.5\textwidth]{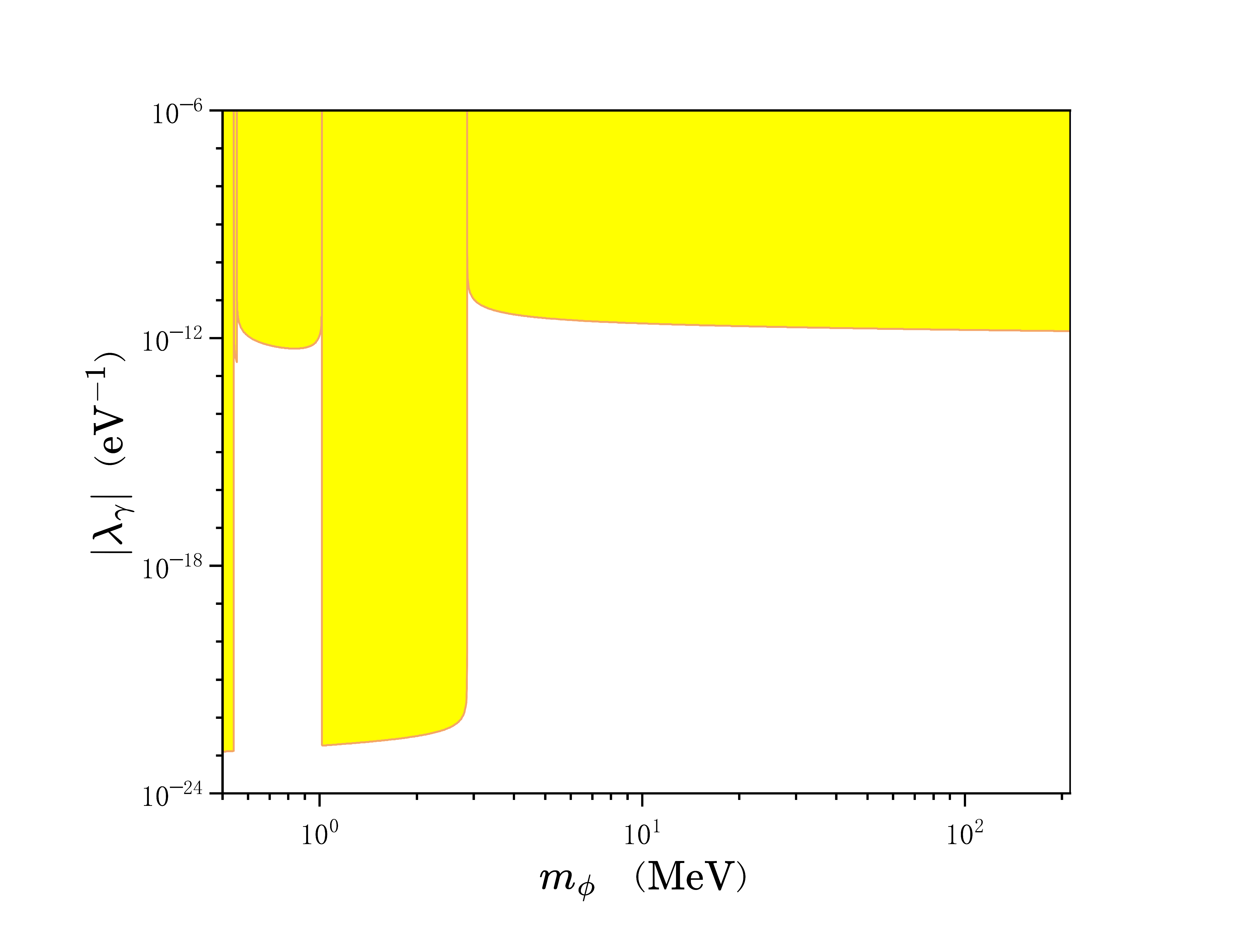}
		\label{fig12}}
	\subfigure[]{
		\includegraphics[width=0.5\textwidth]{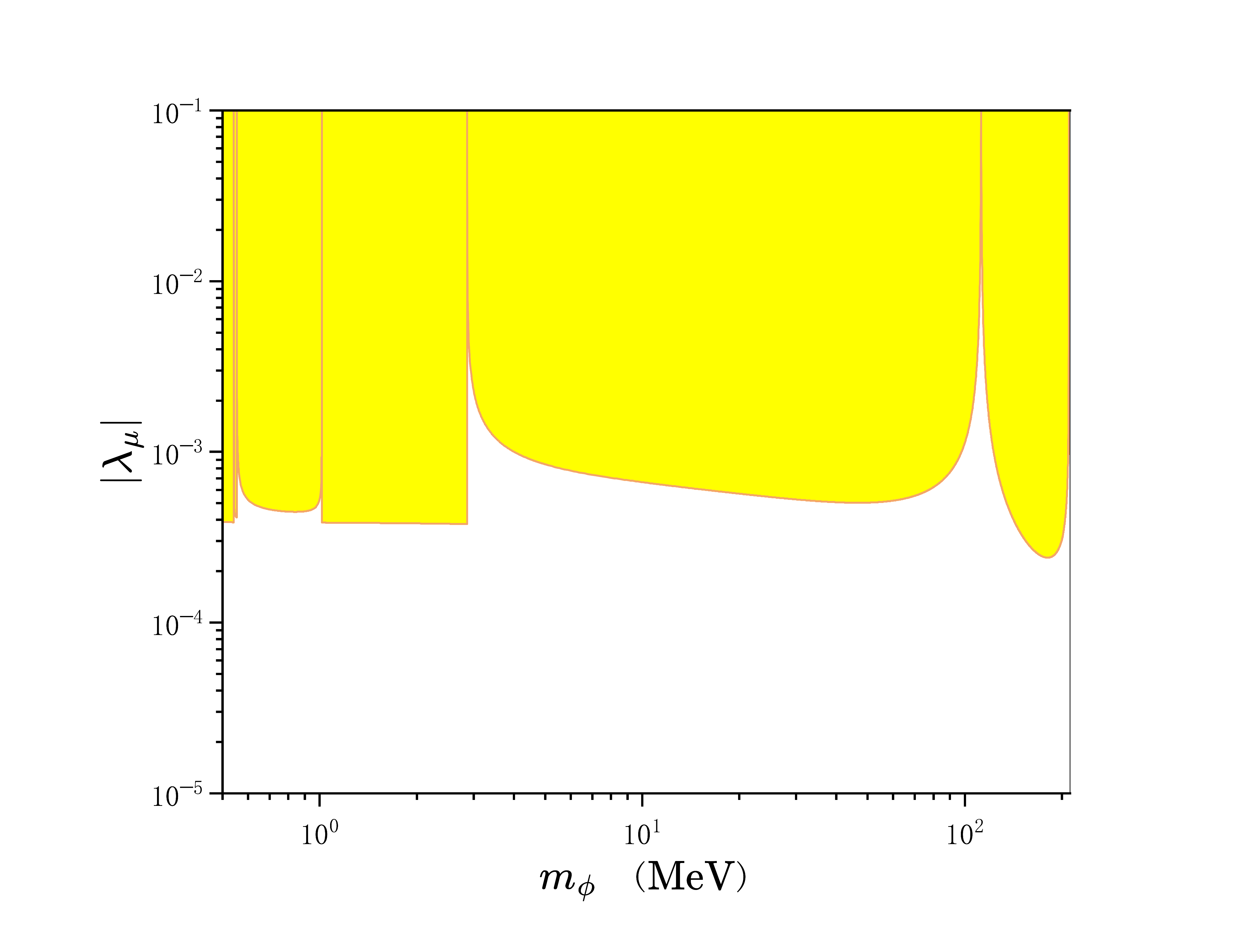}
		\label{fig11}}
	\caption{(a) Full constraint on $\lambda_e$. (b) Full constraint on $\lambda_\gamma$. (c) Full constraint on $\lambda_\mu$.The excluded regions are shown in yellow.}
	\label{fig101112}
\end{figure}

Three coupling parameters ($\lambda_e$, $\lambda_\mu$ and $\lambda_\gamma$) can be constrained with three independent experimental results  (\ref{damuon}, \ref{daelectron}, \ref{etaresult}) simultaneously. We first apply results (\ref{daelectron}) and (\ref{etaresult}) into Eqs. (\ref{deltaa}) and (\ref{etaMICROSCOPE1}) to place constraints on $\lambda_e$ and $\lambda_\gamma$. Then, with the result (\ref{damuon}) inserted into Eq. (\ref{deltaa}) for the muon, we can get the constraint on $\lambda_\mu$.
All three constraints are shown in Figs. \ref{fig101112}, where excluded regions are colored in yellow. For $\lambda_e$ and  $\lambda_\gamma$, the best constraints are located in the mass range $2 m_{e}\lesssim m_{\phi} \lesssim 5.6 m_{e}$. For the mass range $5.6 m_{e}\lesssim m_{\phi} \lesssim  2 m_{\mu}$, the allowed regions are almost flat straps, i.e., constraints are almost independent of the scalar mass. At a typical value $m_\phi= 50\,\rm{MeV}$, the bounds are $|\lambda_e| \lesssim 2.3\times 10^{-5}$, $|\lambda_\mu| \lesssim 5.0\times 10^{-4}$, and $|\lambda_\gamma| \lesssim 1.8\times 10^{-12}{\rm eV^{-1}}$. 

\begin{figure}[htbp]
	\includegraphics[width=0.5\textwidth]{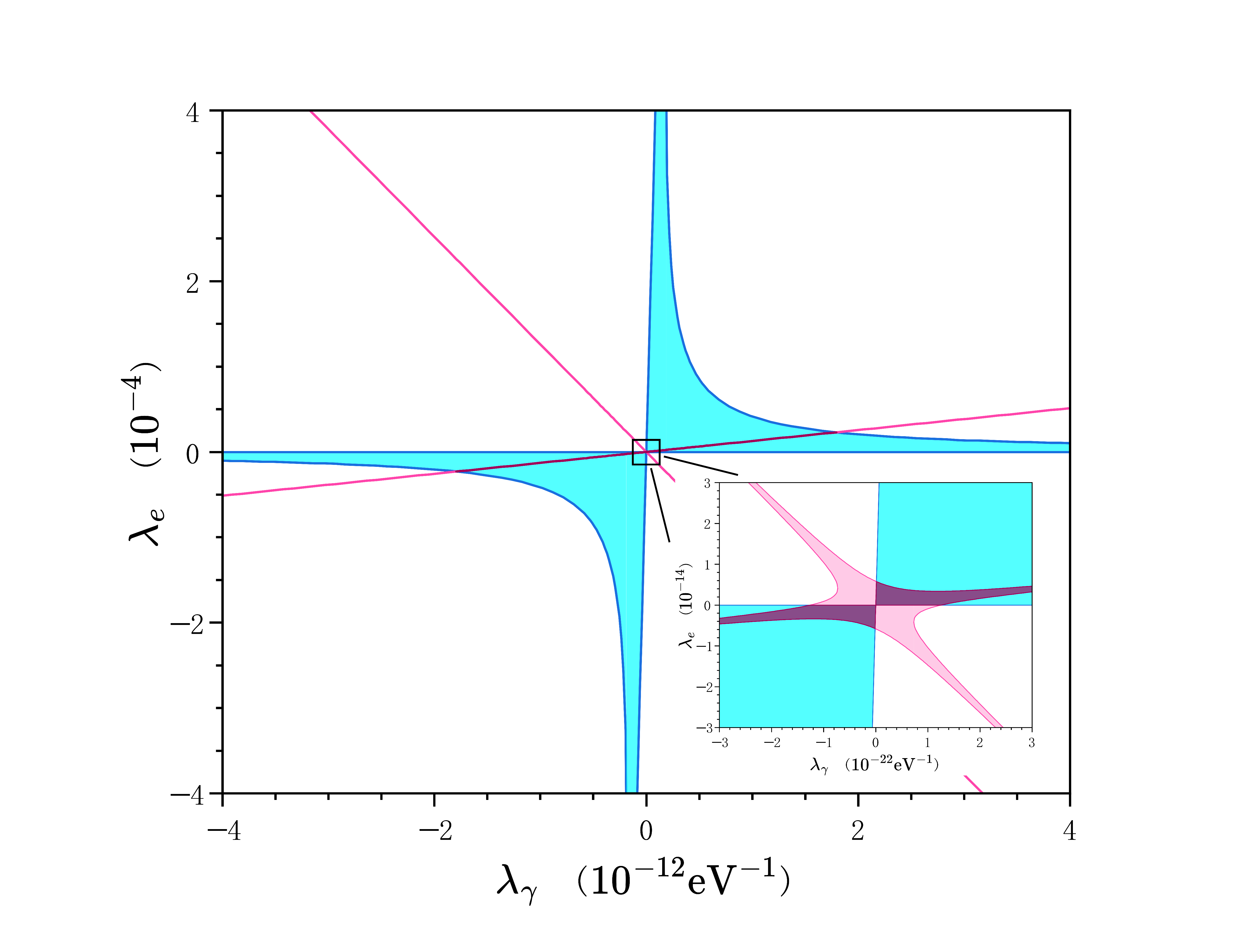}
	\caption{Constraints on the $\lambda_e$-$\lambda_\gamma$ pair at a typical value $m_\phi=50\,\rm{MeV}$. The allowed regions determined by all three experimental results are shown in violet. Allowed regions, set by lepton anomalous magnetic moment measurements alone, are shown in blue. The allowed region determined by the MICROSCOPE result alone is shown in pink.}
	\label{fig13}
\end{figure}

\begin{figure}[htbp]
	\includegraphics[width=0.5\textwidth]{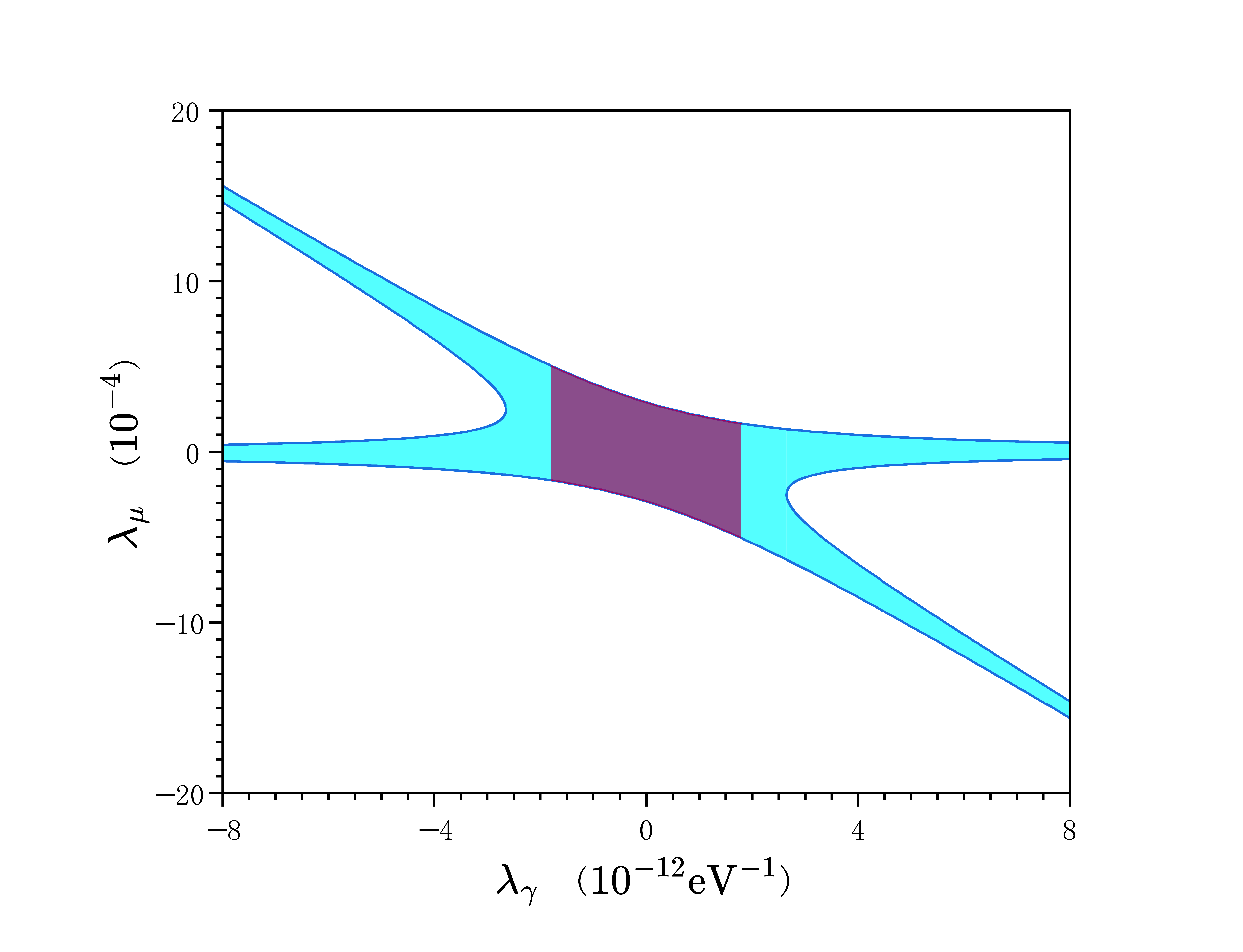}
	\caption{Constraints on the $\lambda_\mu$-$\lambda_\gamma$ pair at a typical value $m_\phi=50\,\rm{MeV}$. The allowed regions determined by all three experimental results are shown in violet. Allowed regions, set by lepton anomalous magnetic moment measurements alone, are shown in blue.}  
	\label{fig14}
\end{figure}

After setting bounds on individual parameters, we find that it is also valuable to work out constraints on correlations among three coupling parameters. At a typical value $m_\phi= 50\,\rm{MeV}$, full
constraints on the $\lambda_e$-$\lambda_\gamma$ and $\lambda_\mu$-$\lambda_\gamma$ pairs are shown as violate regions in Figs. \ref{fig13} and \ref{fig14}. For comparison, constraints, set by the two lepton anomalous magnetic moment measurements alone, are shown as blue regions. Also, according to Eq. (\ref{etaMICROSCOPE1}), the WEP test alone can set a constraint on the $\lambda_e$-$\lambda_\gamma$ pair, which is shown as pink region in Fig. \ref{fig13}. It is obvious that violet regions only cover relatively finite areas in parameter space, while blue ones and pink one spread a large area. This clearly shows the advantage of adopting all three experiments simultaneously to constrain the scalar model. 

\begin{figure}[htbp]
    \includegraphics[width=0.5\textwidth]{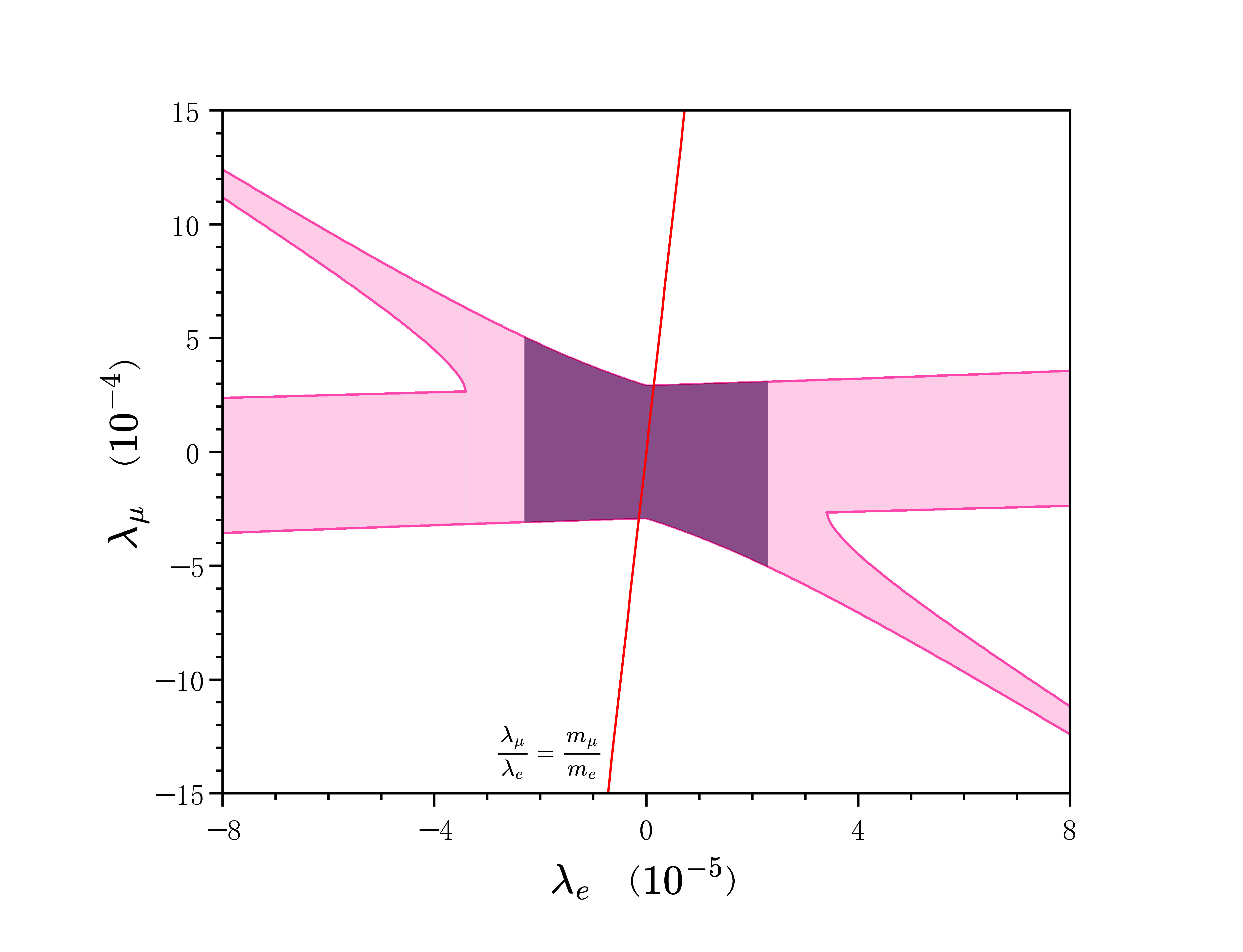}
    \caption{Constraint on the $\lambda_\mu$-$\lambda_e$ pair at a typical value $m_\phi=50\,\rm{MeV}$. The allowed regions determined by all three experimental results are shown in violet. Allowed regions, set by MICROSCOPE result alone, are shown in pink. The red line is the naive scaling value, $m_\mu/m_e$.}
    \label{fig15}
\end{figure}

It is also interesting to look at the $\lambda_\mu$-$\lambda_e$ pair, which is relevant to the so-called naive scaling \cite{FENG2001366,PhysRevD.68.053005,Giudice2012}. People find that, for a board class of new physics models, contributions to lepton anomalous magnetic moments are expected to be proportional to the square of lepton masses. For the linear scalar model, naive scaling implies that $\lambda_\mu/\lambda_e = m_\mu/m_e$. It is evident that naive scaling is favored by three experimental results, as shown in Fig. \ref{fig15}.

\section{Constraints on the minimal SM extension by one scalar}\label{sec:4}

In this section, we work on the minimal extension of the SM scalar sector \cite{SILVEIRA1985136,PhysRevD.93.115016,BURGESS2001709,Patt2006fw,PhysRevD.75.037701,PhysRevD.77.035005,PhysRevD.82.043533}, where an additional real scalar couples indirectly to the SM particles through its mixing with the Higgs field. Following the notation in Ref. \cite{PhysRevD.82.043533}, the Higgs-mixing part of the Lagrangian is
\begin{eqnarray*}
	V_{\varphi}= -\frac{m_h^2}{2}	H^\dagger H +\lambda_h (H^\dagger H)^2+ \mathcal{A} \varphi H^\dagger H + \frac{m_\varphi^2}{2}\varphi^2\, .
\end{eqnarray*}	
$m_h$ is the Higgs mass, which is measured to be 125.2 GeV \cite{PhysRevD.110.030001}. $\mathcal{A}$ stands for the coupling parameter between the Higgs field $H$ and the new scalar field $\varphi$, which is the only coupling parameter in the model.

After the spontaneous electroweak symmetry breaking, one gets two vacuum expectation values: $\left<H^\dagger H\right>=v^2/2$ and $\left<\varphi\right>=\varphi_0$, with $v=$246 GeV. 
As derived in Ref. \cite{PhysRevD.82.043533}, the above interaction will induce some effective couplings between the scalar and the SM fields, which is 
\begin{eqnarray}\label{minimalsme}
	\mathcal{L}_{eff}&=&\frac{\mathcal{A} v}{m_h^2} \left[ g_{hff}\bar{\psi}_f\psi_f + \frac{g_{h\gamma\gamma}}{v}F_{\mu\nu}F^{\mu\nu}\right.\nonumber\\
	&&+\left. \frac{g_{hgg}}{v}F^A_{\mu\nu}F^{A\mu\nu} \right] \phi\, ,
\end{eqnarray}	
where $\phi\equiv \varphi-\varphi_0$. The effective couplings are
\begin{eqnarray*}
g_{hff}=m_f/v\, , \,\, g_{h\gamma\gamma}\simeq \alpha/(8\pi)\, , \,\, g_{hgg}= \alpha_s/(4\pi)\, ,
\end{eqnarray*}
where $m_f$ is the mass of the SM fermion, and $\alpha$ is the fine structure constant. $\alpha_s = \frac{g_3^2}{4\pi}$ is the strong coupling constant, whose numerical value is 0.5 at the running energy scale 1 GeV, as explained in Ref. \cite{PhysRevD.82.084033}.

As calculated in our previous work \cite{Mei2025}, we have 
\begin{eqnarray}
&&\delta a_{l}=\frac{\mathcal{A}^2 {m_l}^2}{m_h^4}\left( a_{sll}(r_l)+\frac{\alpha}{8\pi} b_{sl\gamma}(r_l)\right)\, ,\label{deltaa2} \\	 
&&\eta(\mathrm{Pt,Ti})=\frac{\mathcal{A}^2}{m_h^4}\left(1+\frac{R_E}{\Lambda_{\phi}}\right)I\left(\frac{R_E}{\Lambda_{\phi}}\right) e^{-R_E/\Lambda_{\phi}}\nonumber\\
	&&\times(-1.8 m_e +9.2\times10^{5}\alpha\cdot{\rm eV}\nonumber\\
	&&-1.2\times10^{8}\alpha_s\cdot{\rm eV} -39.7 m_d-39.7 m_u )\nonumber\\
	&&\times(0.21 m_e +1.1\times10^{6}\alpha\cdot{\rm eV}+3.9\times10^{5}\alpha_s\cdot{\rm eV}\nonumber\\
	&&-1.6 m_d -1.1 m_u)\times 10^{36}\, .\,\,\,\,
	\label{etaMICROSCOPE2}
\end{eqnarray}

\begin{figure}[htbp]
    \includegraphics[width=0.5\textwidth]{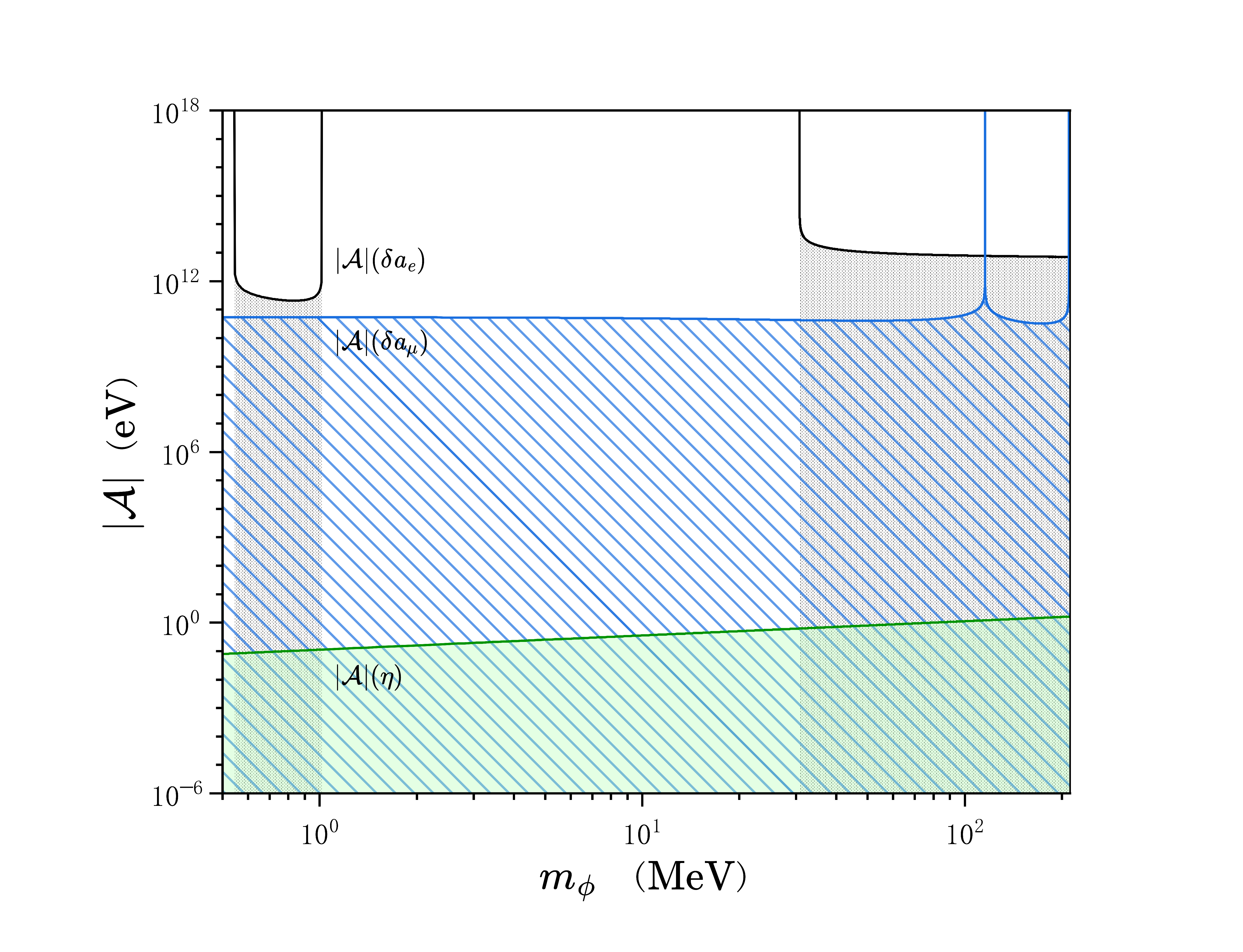}
    \caption{Constraints on $\mathcal{A}$, where allowed regions by three experimental results are drawn in different shadowed areas. $\mathcal{A}(\eta)$ is allowed in green area, $\mathcal{A}(\delta a_{e})$ is allowed in grey area, and $\mathcal{A}(\delta a_\mu)$ is allowed in area filled with blue diagonal lines.}
    \label{fig18}
\end{figure}

By solving Eqs. (\ref{deltaa2}) and (\ref{etaMICROSCOPE2}), we can set three independent bounds on $\mathcal{A}$ with three experimental results, (\ref{damuon}), (\ref{daelectron}) and (\ref{etaresult}), as shown in Fig. \ref{fig18}. The allowed regions by three experimental results are drawn in corresponding shadowed areas. The bound from the result (\ref{etaresult}) is the best one, where $|\mathcal{A}|\lesssim 0.79 \,\rm{eV}$ at a typical value  $m_\phi= 50\,\rm{MeV}$. Note that, in the mass range $1.0\,{\rm MeV}\lesssim m_{\phi}\lesssim30.7\,{\rm MeV}$, there is no overlap among three shadowed areas. This implies that the minimal SM extension by one scalar is not favored by all three experiments in this mass range.

\section{Conclusion and discussion}\label{sec:5}

The lepton anomalous magnetic moment and the WEP violation can serve as stringent probes for searching new physics beyond the SM. Assuming that the discrepancy of the lepton anomalous magnetic moment and the WEP violation are all caused by a sub-GeV scalar, we can use three experiments jointly to constrain three coupling parameters in the reduced linear scalar model. The naive scaling relationship between the scalar-electron coupling $\lambda_e$ and the scalar-muon coupling $\lambda_{\mu}$ is favored by three experiments. However, for the minimal SM extension by one scalar, it turns out that it is not favored by three experiments in the mass range $1.0\,{\rm MeV}\lesssim m_{\phi}\lesssim30.7\,{\rm MeV}$.

For the muon anomalous magnetic moment, the community is representing concerted effort to resolve the tensions among data-driven method as well as to reduce the uncertainty toward sub-percent precision to match the accuracy of experiment \cite{wp25}. For the electron anomalous magnetic moment, there are also on-going efforts towards new measurements of the fine structure constant \cite{damop2025_n0900003} to resolve the currently unexplained tension between measurements with Rubidium \cite{Morel2020} and Cesium \cite{Parker2018}. Furthermore, some space-based projects, like STE-QUEST \cite{PhysRevD.109.064010}, pan to extend the WEP test to the $10^{-17}$-level. The resolution of tension in the lepton anomalous magnetic moment, as well as future improvements in both theoretical and experimental methods, will help the search of new physics. Better bounds on new scalars in the sub-MeV to sub-GeV mass range could be set in the future.

\begin{acknowledgments}
	This work was supported by the Technological Innovation 2030 "Quantum Communication and Quantum Computer" Major Project (Grants No. 2021ZD0300603 and No. 2021ZD0300604), the Hubei Provincial Science and Technology Major Project (Grant No. ZDZX2022000001), and the Shandong Provincial Natural Science Foundation (Grant No. ZR2023QA143).
\end{acknowledgments}

\bibliography{2026ScalarCsRef.bib}

\end{document}